\documentclass[conference]{IEEEtran}

\usepackage{cite}
\usepackage{amsmath,amssymb,amsfonts}
\usepackage{graphicx}
\usepackage{textcomp}
\usepackage{xcolor}
\usepackage{subfigure}
\usepackage{breqn}
\usepackage{algorithm}
\usepackage{algpseudocode}
\usepackage{bm}

\newcommand{\sssec}[1]{\vspace*{0.05in}\noindent\textbf{#1} }
\DeclareMathOperator*{\argmax}{argmax} 

\newcommand{\name}{Medusa}

\begin{document}

\title{\noindent Flexible Waveguide for Accurate Tumor-Treating Field Delivery towards Personalized Treatments}

\author{\IEEEauthorblockN{Yiwen Song}
\IEEEauthorblockA{\textit{Carnegie Mellon University}\\
Pittsburgh, PA, USA}
\and
\IEEEauthorblockN{Swarun Kumar}
\IEEEauthorblockA{\textit{Carnegie Mellon University}\\
Pittsburgh, PA, USA}
\and
\IEEEauthorblockN{Eric Glasgow}
\IEEEauthorblockA{\textit{Georgetown University}\\
Washington D.C., USA}
}

\maketitle

\begin{abstract}

This paper introduces a power delivery system, \name, for a new cancer therapy modality -- Tumor-treating fields (TTFields), which exposes cancer cells to 100-500 kHz RF radiation to limit their growth. 
\name\ aims at solving the problem of massive experiment on zebrafish embryo xenografts to test the effectiveness of different combinations of TTField with other cancer therapies, such as chemotherapies.
One embryo xenograft is placed inside a well inside a microplate.
Current TTField delivery testbed relies on contact electrodes inside culture mediums connected to signal generators, which is difficult to scale.
\name\ is a soft, rapid prototyping system that combines a TTField generation circuit and liquid metal-based waveguide.
The soft waveguides can effectively concentrate and deliver accurate power levels to each well, allowing self-defined experiments.
This paper studies the principle and design of the waveguide, and validates the system on microplate with zebrafish embryos and in-vitro pork tissue samples.
We show an improvement of power concentration of 38\%.
Through a waveguide arrangement algorithm, \name\ is able to achieve 0.5~V/cm accuracy of electric field intensity towards a targeted distribution.

\end{abstract}

\section{Introduction}\label{sec:intro}

\begin{figure*}[!h]
    \centering
    \includegraphics[width=0.9\linewidth]{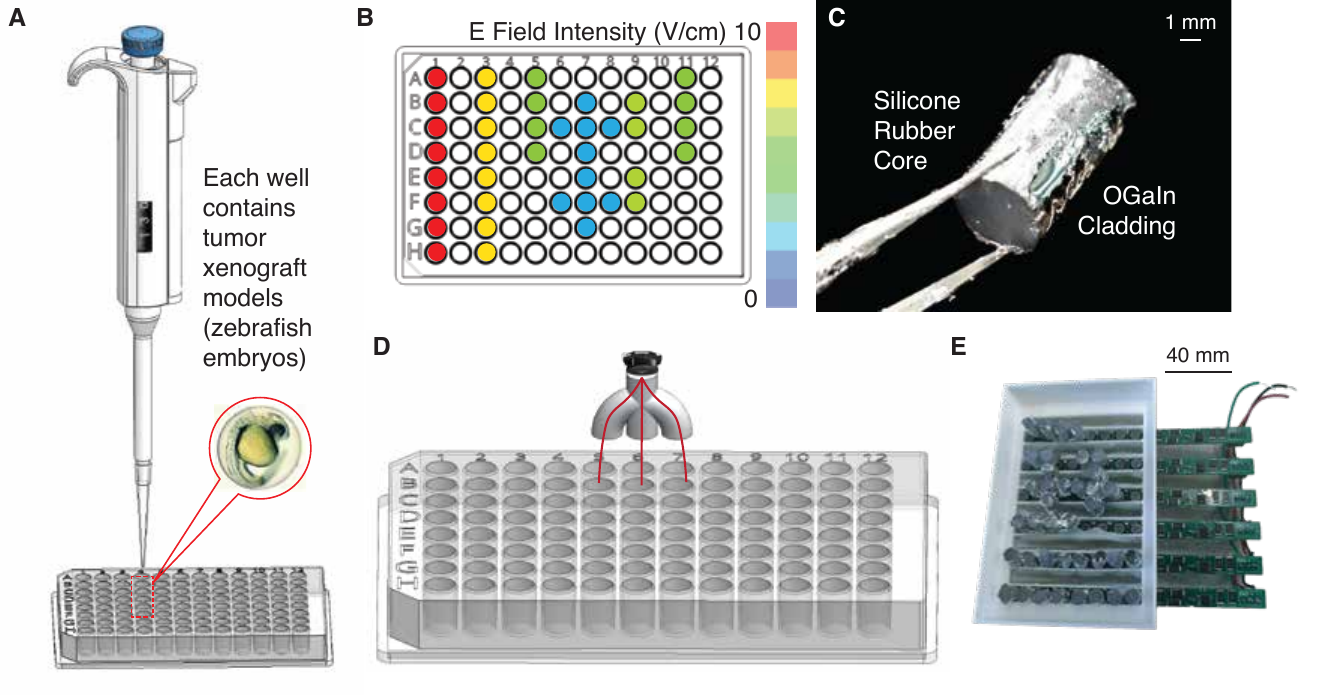}
    \caption{Introduction to \name: (A) State-of-the-art treatment plans include deploying xenograft models into different wells in a microplate. Then different combinations of therapies are applied to the xenografts and the treatment effectiveness is observed through survival rate and cancer cell growth. (B) To personalize TTFields, we require different levels of power exposure applied to each well in the microplate. The power needs to be accurately controlled so that the evaluation result is robust. (C) To meet such requirements, we design and fabricate flexible waveguides to concentrate and control the power at each well precisely. (D) The branches of the waveguide can be configured variously, such as stretching, compressing, bending, etc. (E) A fabricated prototype of a cap for microplates that delivers the TTField according to the intensity displayed in B.}
    \vspace*{-0.1in}
    \label{fig:intro-figure}
\end{figure*}

This paper investigates directional and customizable power delivery for tumor-treating fields (TTFields) for personalized TTField treatment plan.
TTFields refer to a specific type of electromagnetic wave within frequencies between 100~kHz to 500~kHz~\cite{davies2013tumor,wenger2018review,porat2017determining,luo2020tumor}.
Discoverd in 2004~\cite{kirson2004disruption} and FDA-approved in 2011~\cite{fda-approval}, they have shown a potential benefit for treatment for certain cancer types such as Glioblastomas~\cite{guo2022tumor, karanam2021overview}, breast adenocarcinoma~\cite{pavesi2016engineering}, and pancreatic adenocarcinoma~\cite{giladi2014mitotic,wang2019integration}.
Commercialized RDA-approved clinical trial equipments such as Novocure~\cite{chaudhry2015novottf} exist for patients with glioblastoma multiforme~\cite{fonkem2012novottf}.
However, due to the operating principle of TTField by alternating cell membrane polarization~\cite{chang2018tumor,aguilar2021permeabilizing,karanam2021overview}, the optimal and effective TTField strength varies for different cancer types and patients. 

A common approach to a personalized targeted therapy is to try different combinations including TTField, chemotherapies, radiotherapies, etc., via in-vitro experiments, and select those that were most effective~\cite{gamble2021zebrafish,sachs1994pig,barski2017bladder}.
In such a process, the cancer cells are obtained by pathological sectioning and cultured. 
Then the cells are injected into xenografts (e.g., zebrafish embryos, lab rats, pigs, etc.), and treatments are evaluated on these animal models with different designed combined therapies. 
A scalable xenografting process is required to quickly filter a small number of candidate therapies among the massive possible therapy combinations.
However, current contact electrode-based TTField delivery method is not scalable enough as the TTField strength is not uniform within a small area, while a large area restrains scalable expansion of a large number of therapy combinations.
Moreover, as the electrodes are within the culture medium, they experience electrochemical reactions and release ions, form coordination complexes, or act as catalysts, especially when the medium contains chemotherapy drugs such as Cisplatin~\cite{low2024advances} and doxorubicin~\cite{liu2021cancer}.

This paper proposes \name, a low-cost, rapid-prototyping, contactless TTField delivery method that compromises the flexibility and accuracy of the desired electric field, and can be easily mounted on a microplate.
\name\ introduces a soft liquid metal-based waveguide that couples with the TTField and enables accurate, narrow-beam power delivery of the low-frequency TTField.
We specifically design multi-branch waveguides that scale to a microplate with multiple wells. 
Our platform can be rapidly prototyped and customized to specific requirements. 
We implement and evaluate \name\ on microplates with zebrafish embryos and evaluate the propagation of TTField through in-vitro tissues, demonstrating high accuracy in distributing RF power as desired within and across wells, and showing that the system is effective in delivering TTField.
This paper neither involves any in vivo biological experiments nor comments on the effectiveness of TTField.

\name\ achieves accurate control of low-wavelength electromagnetic waves by flexible waveguides.
Past wireless power delivery, including wavelength-size directional antennas~\cite{king1997directional,milligan2005modern}or multi-antenna beamforming~\cite{xue2018microcomb,yang2015fifty} do not work for TTField due to the large wavelength (3000~m for 100~kHz). 
Instead, we consider a near-field power delivery method by utilizing resonating waveguides. 
From the hardware perspective, a high-power TTField generation circuit excites a single-tone signal. The transmission coil is then connected to a waveguide, which is designed to match the impedance between the coil and air, resulting in a maximum transmission rate. Finally, we co-design a multi-branch waveguide system with the microplate to enable programmable TTField delivery.
On the algorithmic side, we design a power delivery algorithm to plan the selection and installation of each waveguide on the microplate such that the error between the required TTField distribution and the actual distribution is minimized.

\name's design allows rapid prototyping of an array of waveguides that deliver TTField to the microplate. Compared with using multiple bulky signal generators that are tuned to different power levels and electrodes to deliver TTField, \name\ proposes to use soft waveguides that can be massively produced following a molding procedure, and allow for large-scale testbed that conduct experiments on a large set of embryos. 
\name\ first designs a self-oscillating circuit as the signal source. 
Some state-of-the-art TTField testbeds~\cite{gilpin2023field} use signal generators to generate the desired amount of E-field inside the culture medium. 
In such a way, a separate power source is needed for each testbed to control the power delivered to each testbed. 
\name\ uses a self-oscillating circuit to generate the TTField at the desired frequency to reduce experiment overhead. The self-oscillating circuit selectively amplifies the 143~KHz TTField frequency by a feedback loop formed with a lumped RC filter and an amplifier. According to measurement, the circuit is capable of generating a 3.4~V oscillating sinusoidal voltage output with a Q factor of 4.1. By pairing the output coil with the following flexible waveguide, \name\ is capable of creating a wide range of self-definable electric field output to each well in a microplate up to 10~V/cm, which reduces the experimental overhead for TTField researchers.

The key hardware contribution to \name's design is the multi-branch waveguide that is impedance-matched to provide TTField radiation at desired regions with tiny energy loss. It can be configured to support different RF field distributions (Figure~\ref{fig:intro-figure}D). We explore achieving this by building on advances in soft robotics alongside soft material selection to enable favorable waveguide properties, including selecting silicone rubber core with high dielectric constant and low dielectric loss, and selecting oxidized eutectic Gallium-Indium (OGaIn) as the cladding for the ease of fabrication and flexibility. 
To enable different EM field strengths to different points on the plate, \name\ designs multi-branch waveguides that can combine, split, or null RF energy to engineer desired distributions of power levels across the microplate wells while limiting unwanted leakage of RF (Figure~\ref{fig:intro-figure}E). The design process is done by leveraging high-accuracy computer-aided simulation. A rapid prototyping fabrication process by molding the silicone rubber core and smearing the OGaIn cladding.

The final step for a TTField delivery system is designing a waveguide deployment algorithm to find the appropriate deployed waveguides so that the desired electric field distribution on the microplate can be matched. 
Since we developed different waveguide configurations that alter the electric field strength and distribution, we developed an iterative algorithm to combine the waveguides to a microplate lid, and the combined output of the waveguides can achieve a close estimation of the desired E-field values. 
The problem is a set cover problem that takes exponential computational complexity. 
To simplify the computational cost, we use a greedy-based approach to reduce the complexity. 
Experiment results show that the algorithm provides high accuracy with low running costs. Our experimental results show that the deviation from received energy at the desired point of 0.5~V/cm, within the margin of error for TTField delivery systems~\cite{bomzon2020influence,atya2021lung}.

\section{Related Work}


\textbf{State-of-the-art TTField platforms: } TTFields have been widely validated on cell, animal experiments, and human clinical trials. Novocure~\cite{chaudhry2015novottf} provides commercialized FDA-approved clinical trials for patients with glioblastoma multiforme~\cite{fonkem2012novottf}, and reports from the company show that TTFields provide effectively increased 1-year and 5-year survival rates while reducing the risk of serious side effects from chemotherapies. The product uses electrodes that are attached to the patient's head to provide constant all-day radiation~\cite{munster2019effects}. 


\noindent\textbf{Multi-Antenna beamforming: } Multi-antenna and distributed beamforming have been widely studied for communication~\cite{song20232ace,wang2020x,zhao2020m,9442429,10.1145/3230543.3230578}, far-field wireless charging~\cite{fan2020towards,iyer2018charging,liu2022efficient}, wireless powering~\cite{popovic2013low,song2021wireless,sasatani2021room}, and actuation~\cite{wang2023wireless, song2023navigating}. Commonly such beamforming is based on channel probing~\cite{9502046, palacios2018adaptive,xie2015precise} and coherent combining of signals from multiple sources~\cite{van1988beamforming}. Prior work has also explored blind beamforming, without an active receiver that provides channel feedback, such as PushID~\cite{wang2019pushing}, IVN ~\cite{10.1145/3230543.3230566}, TextileSense~\cite{10.1145/3615450}, etc. However,  such systems operate at a high frequency, where the antennas are apart at least half the wavelength away~\cite{molisch2017hybrid}, and the phases of the signals are adjusted according to the traveling distance from the source to the receiver. In this paper, we deal with TTFields, which are at low-frequency and high wavelength, making it impossible to run traditional beamforming with phase adjustments, since the distance between the antennas and the traveling distance is negligible compared to the wavelength. Unlike the state-of-the-art methods, \name\ proposes a flexible-waveguide-based mechanical beamforming solution that uses multi-branch waveguides and actuation methods to control the power levels at different regions of interest.

\noindent\textbf{Flexible waveguides: } Waveguides are a type of electrical component that guides the propagation of electromagnetic waves through a certain route~\cite{marcuvitz1951waveguide,snyder1983optical,halir2015waveguide}. Traditional waveguides are rigid, metallic components that are bulky and restrict mobility, and thus are restrained in certain use cases~\cite{wisbey2010effect}. Flexible waveguides are often used in transmission lines such as coaxial cables, fiber optics, etc. At high frequencies, flexible waveguides often serve as wired communication media, e.g., Terahertz~\cite{righini2009terahertz}, optics~\cite{arumugam2001optical,peters2010polymer}, and visible light~\cite{chi2020visible}. Waveguides that can be actuated by NIR lights have also been proposed where light is used as an actuation method~\cite{kuenstler2019liquid}. However, developing flexible waveguides to carry low-frequency radiation of TTFields remains an open challenge that \name\ addresses.

\vspace*{-0.1in}
\section{Overview \& Design Decisions}\label{sec:overview}

\name\ is a multi-branch waveguide mechanical beamforming system to control EM distributions in testing TTFields on zebrafish embryo xenografts placed on a microplate. Below we highlight a few key design decisions of \name\ and the technical challenges that it addresses: 

\sssec{Why Waveguides vs. Traditional Beamforming? } \name\ guides the electromagnetic field in the TTField using waveguides rather than traditional beamforming, since introducing the required antenna spacing and phase adjustments in the multi-kilometer wavelength contexts of TTFields is challenging. \name\ therefore employs waveguides -- an alternate approach to distributing energy patterns. Since the microplate is placed in a controlled lab setting rather than in the wild, waveguides are an entirely feasible option. Designing waveguides at such low frequencies, however, is a challenge.  At such a low frequency (wavelength$\approx3$~km), traditional antennas do not exist in such a low form factor (less than 1/100000 the wavelength)~\cite{fallahpour2017antenna,hansen1981fundamental}. Therefore, we have to use near-field inductive coil antennas as transceivers. The antenna and the waveguide are placed on top of the microplate that contains xenograft models, as shown in Fig.~\ref{fig:intro-figure}(D).  Each well of the microplate contains one xenograft model, which is a zebrafish embryo injected with one cancer cell. Sec.~\ref{sec:material} designs and analyzes the EM field distribution of \name's waveguides.

\sssec{Why should the Waveguides be Flexible? } While waveguides are typically rigid, allowing flexibility enables easy re-configuration in choosing which wells to irradiate on a microplate, for various desired durations of time. To achieve this, we design a flexible waveguide with a silicone rubber core as structural support and liquid metal cladding to direct the transmission of TTField electromagnetic power in Figure~\ref{fig:intro-figure}(C). The flexibility can be used to increase mobility and achieve precise power control using actuation methods. We elaborate on our approach to achieve this in Sec.~\ref{sec:single-branch-waveguide}.

\sssec{Why should the Waveguides be Multi-Branch? } Allowing for multiple branches allows for \name's waveguide system to be used in multiple general forms that offer enhanced control of RF energy distributions across the microplate, as shown in Figure~\ref{fig:intro-figure}(D). We design a holistic power control system that manages the EM distribution across the microplate in Sec.~\ref{sec:power-control}.



\section{\name's Design}\label{sec:design}

\name's waveguides are designed for three important properties: flexibility, energy focus capability, and controllability. 

\begin{figure*}[!h]
\centering
    \includegraphics[width=0.85\linewidth]{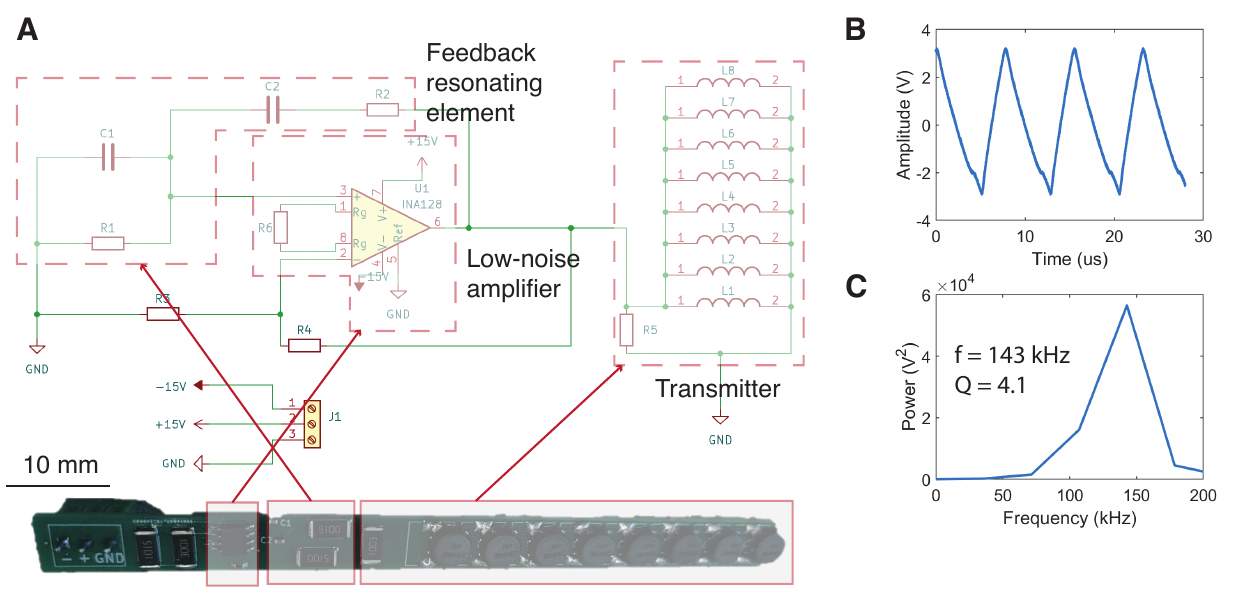}
    \caption{TTField generation circuit of \name: (A) TTField generation circuit that is composed of a feedback resonating element, a low-noise amplifier, and an array of transmitters. (B) The electric field that is generated by the generation circuit. (C) The power spectrum of the generated electric field, yields a Q factor of 4.1.
    }
    \label{fig:hardware}
\end{figure*}

\subsection{Near-field TTField generation}


\name\ designs a self-excitation oscillation circuit for the generation of the TTField. The values of the RC resonating element can be adjusted to produce different output frequencies, and the input voltage can be adjusted to produce different E-field intensities. The oscillation circuit is shown in Figure~\ref{fig:hardware}A. The oscillation circuit is composed of a resonating element and an amplifier. The circuit filters the oscillation frequency determined by the RC circuit from the ambient circuit noise, and amplifies the energy through the amplifier. 
Figure~\ref{fig:hardware}B shows the measured output amplitude between the transmitter and the ground, and in Figure~\ref{fig:hardware}C we can infer that the center oscillating frequency is 143~kHz with a Q factor of 4.1. 

\subsection{Waveguide Design}\label{sec:material}

\name\ is designed with materials that support good focus for electromagnetic energy, have good shape-deformation capabilities and are bio-compatible (limiting damage to cells in close proximity). 

\noindent\textbf{Core: } The waveguide core must be flexible and low-loss, non-conductive to enable high power efficiency. Considering bio-compatibility and cost of fabrication, silicone rubber is suitable as the core. Multiple types of silicone rubber, ranging from different curing durations, hardness, flexibility, and viscosity are among the choices~\cite{cai2010raman,vorvolakos2003effects}. \name\ requires the silicone rubber to be hard enough to support itself and the attached antenna, but also flexible enough to be actuated to realize power control with minimal wear. Moreover, the silicone rubber should have minimum viscosity to avoid damage to cells in close proximity. Considering all these design choices, we selected the EcoFlex-0030 silicone rubber, which has 10 psi modulus,  900\% elongation capability, and 38 pli tear resistance~\cite{darby2022modulus,ecoflex0030}. The medium modulus and high flexibility endurance allow the waveguide to obtain great flexibility performance for accurate power control~\cite{lee2018mechanical}.

\vspace*{0.05in}\noindent\textbf{Cladding: } The regular cladding for waveguides is composed of rigid metals such as copper, aluminum, or steel. However, in a flexible waveguide, even sprayed cladding with such rigid metals would start to break, crack, and eventually peel off when the waveguide experiences shape changes. Therefore, we desire a conductive material that can effectively infiltrate silicone rubber,  is liquid, and tolerant to shape change without losing connectivity and conductivity~\cite{chen2020liquid}. To fulfill this requirement, we select the eutectic Gallium-Indium alloy as the ideal material since it bounds well with the silicone rubber core. It is liquid at room temperature (20 degrees Celsius) and remains highly conductive even when the waveguide is stretched or bent to a large extent~\cite{zhao2023smart,dickey2008eutectic}.

\begin{figure}
    \centering
    \subfigure[Circle]{\includegraphics[height=0.28\linewidth]{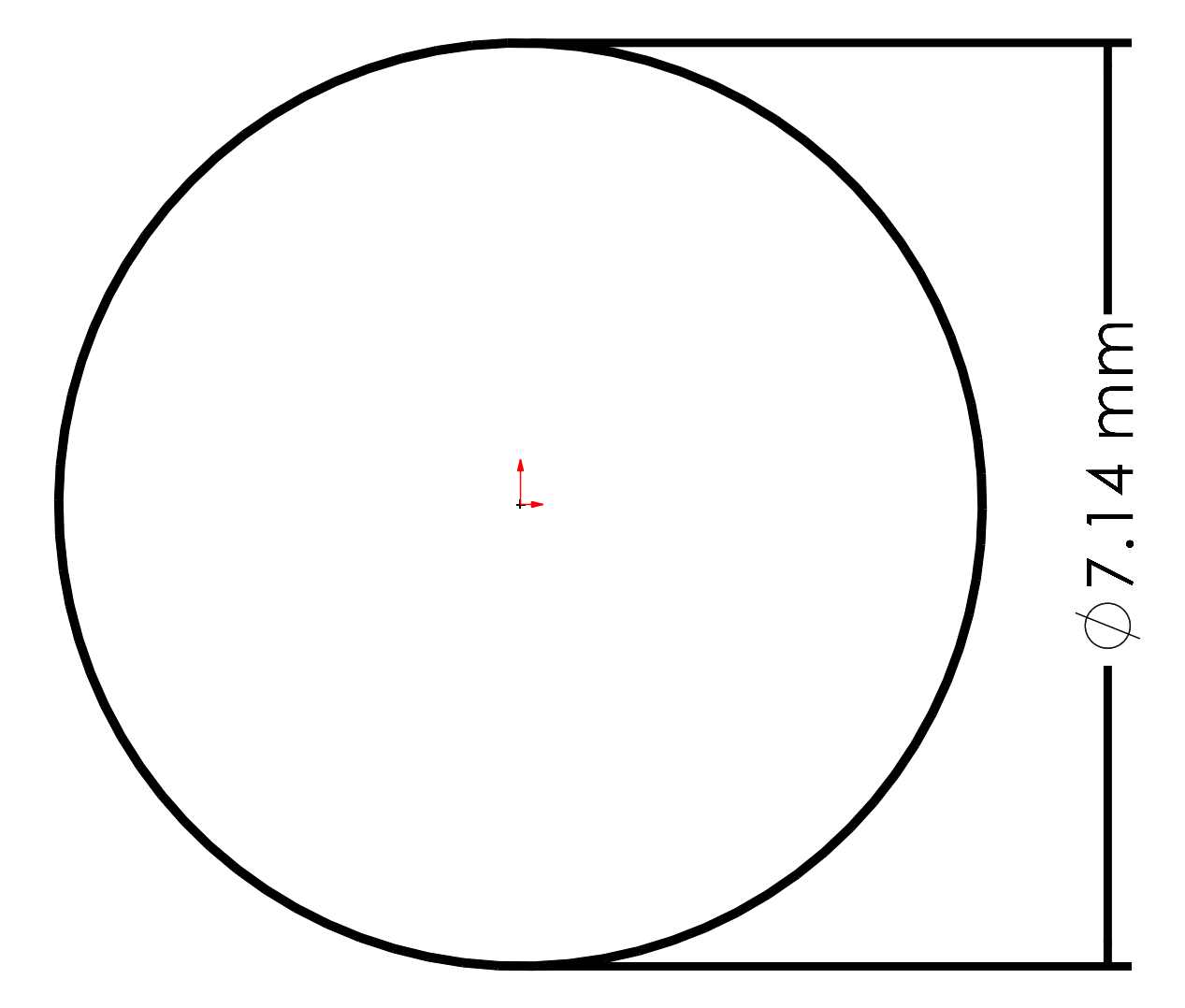}}
    \subfigure[Rectangle]{\includegraphics[height=0.28\linewidth]{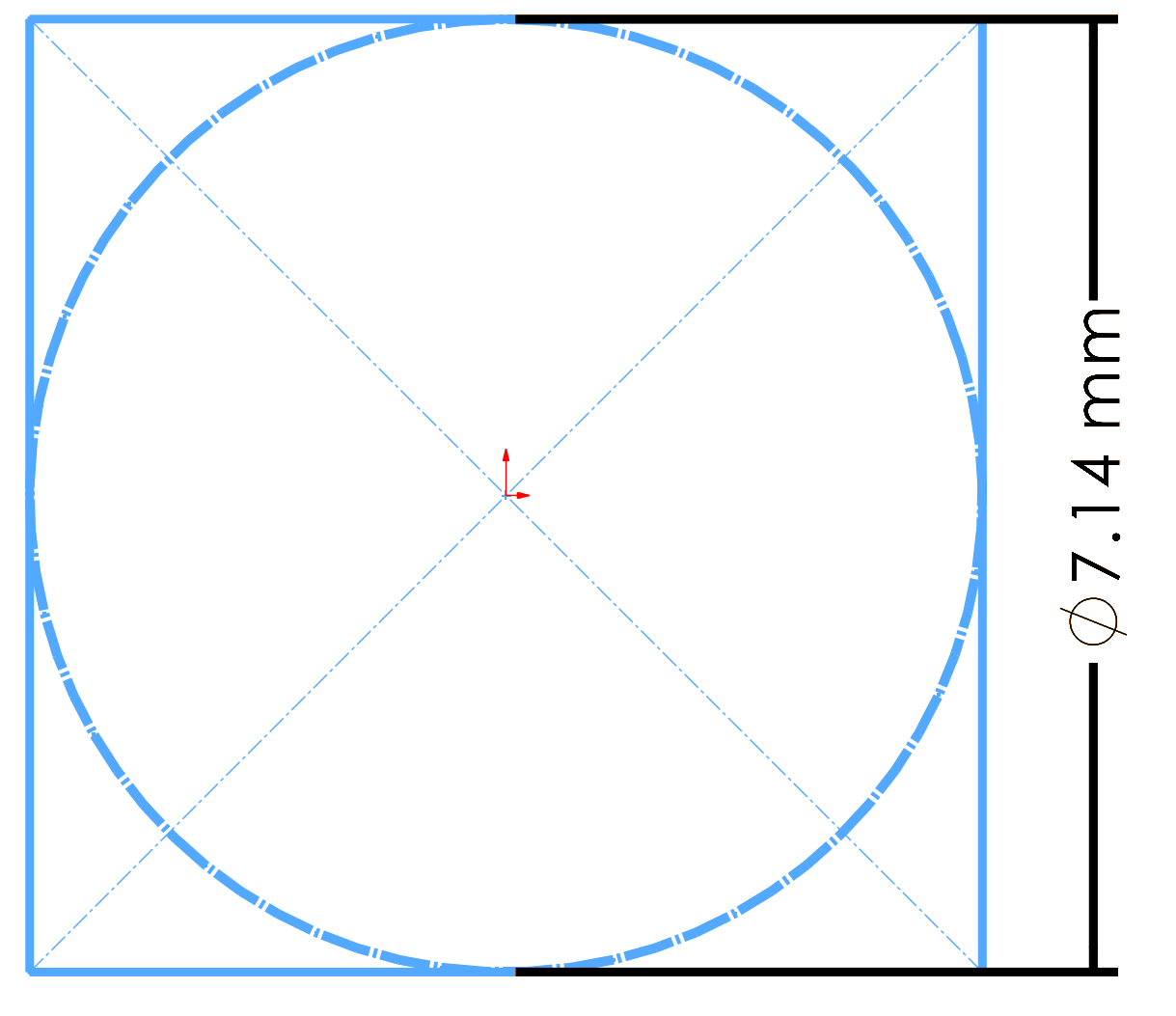}}
    \subfigure[Triangle]{\includegraphics[height=0.28\linewidth]{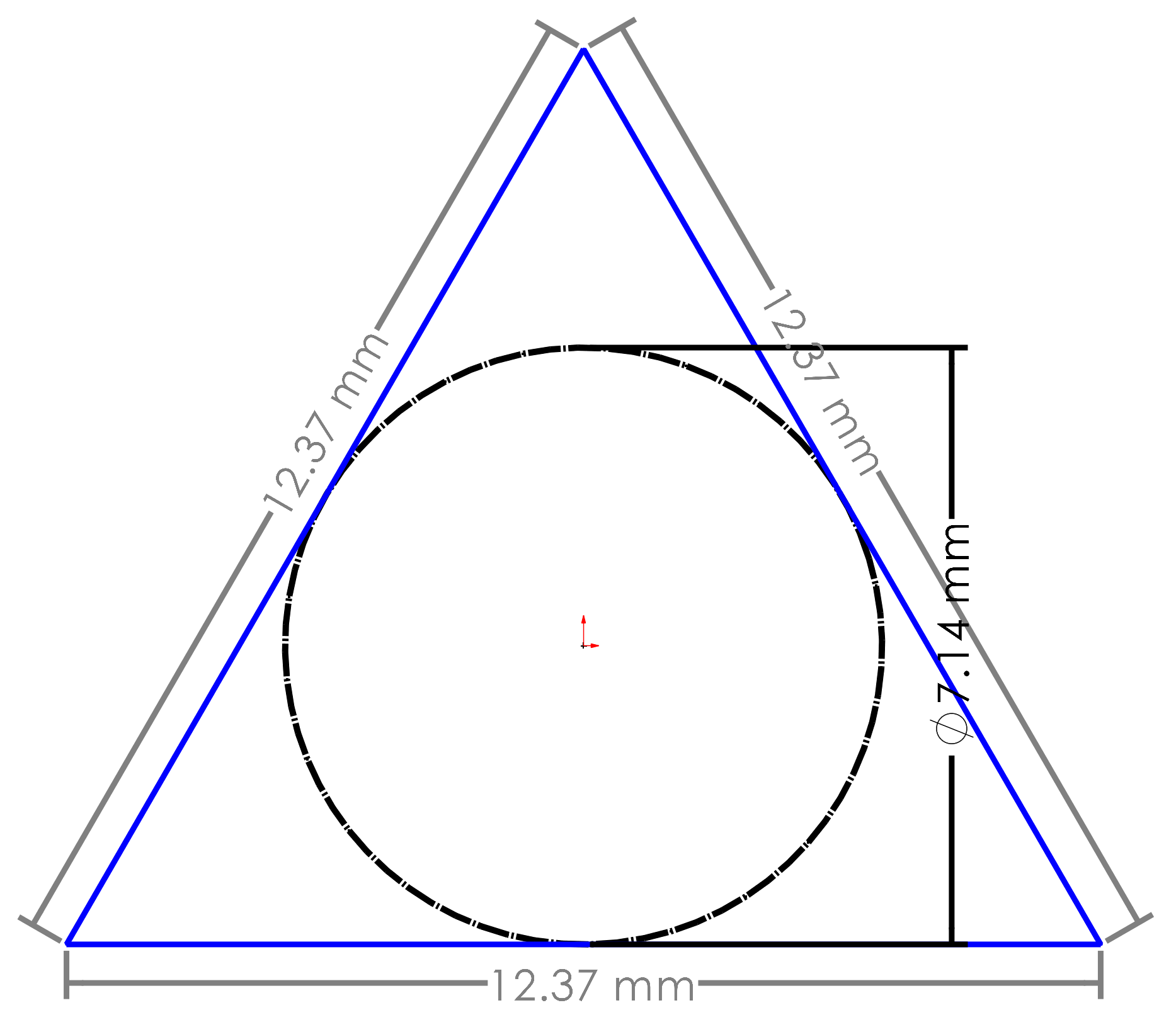}}
    \vspace*{-0.1in}
    \caption{3 different cross sections for the waveguide}
    \vspace*{-0.2in}
    \label{fig:waveguide-cross-section}
\end{figure}

\begin{figure}
    \centering
    \subfigure[No waveguide]{\includegraphics[width=0.45\linewidth]{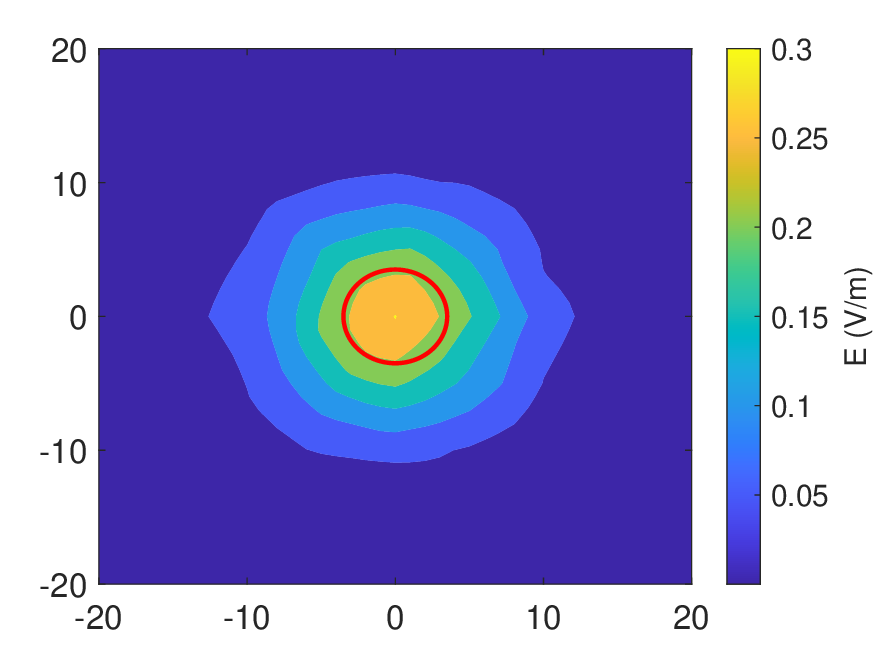}}
    \subfigure[Circle waveguide]{\includegraphics[width=0.45\linewidth]{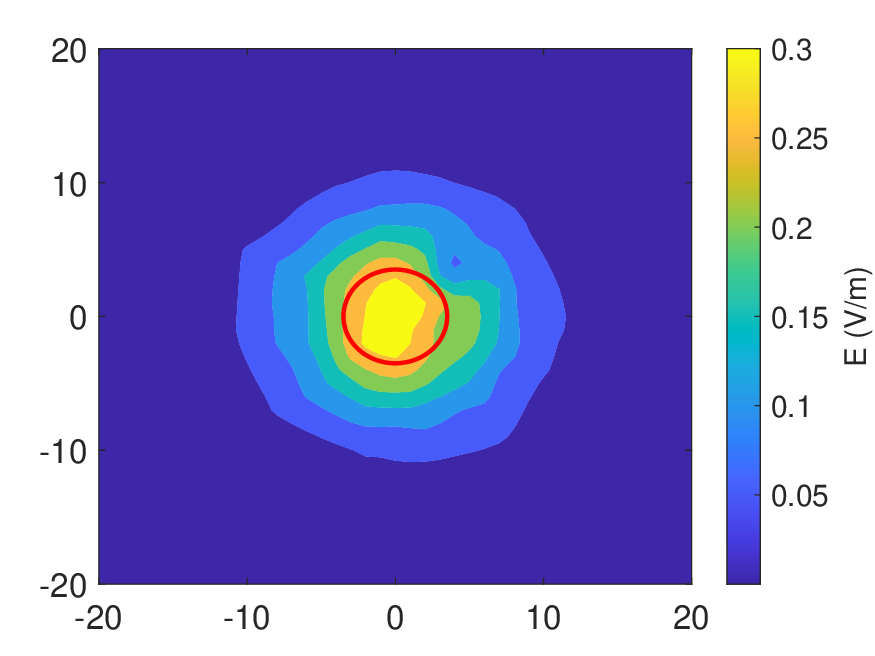}}
    \vspace*{-0.1in}
    \subfigure[Rectangular waveguide]{\includegraphics[width=0.45\linewidth]{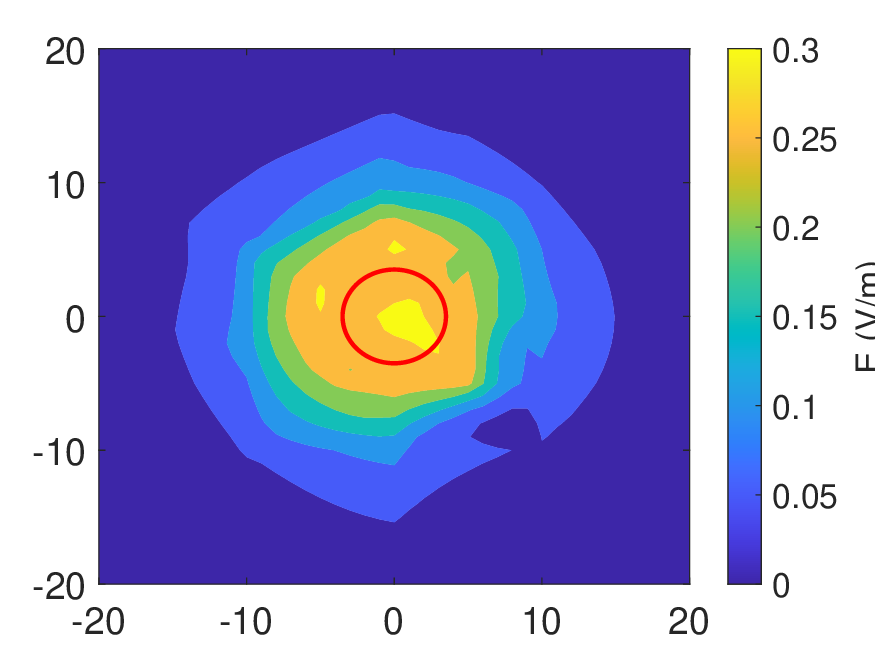}}
    \subfigure[Triangular waveguide]{\includegraphics[width=0.45\linewidth]{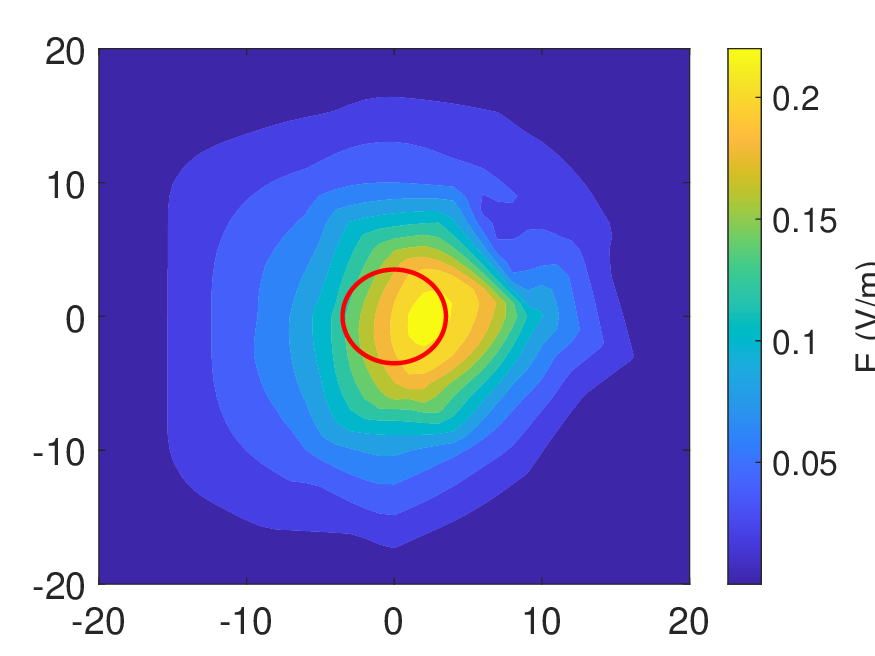}}
    \vspace*{-0.05in}
    \caption{EM field distribution with/without waveguide}
    \vspace*{-0.05in}
    \label{fig:Efield-distribution-simulation}
\end{figure}

\subsection{Single-branch waveguide}\label{sec:single-branch-waveguide}

To achieve maximum power delivered to the desired point, we need to carefully design the geometry of the waveguide. State-of-the-art waveguides have different cross-sections, lengths, and materials. Since we have discussed waveguide material selection in Sec.~\ref{sec:material}, this section focuses on the design choices of the cross sections and lengths.

Three common cross-sections of the waveguide exist in waveguides that operate at higher frequencies: circular, rectangular, and triangular, as shown in Fig.~\ref{fig:waveguide-cross-section}. We select the three cross-sections since they are fabrication-friendly and mechanically resistant to shear forces so that they do not deform or break easily due to disturbance and mobility. 
We simulate in Ansys Electronics HFSS with an electric field created by a coil, as specified by the coil antenna of TTField. Since the antenna has a 7~mm diameter cross-section, the waveguide needs to contain an inscribed circle larger than 7~mm diameter. Moreover, to fabricate the waveguide, we need metallic molds that are infiltrative by silicone rubber, but not stick to it. To reduce the fabrication cost of the metallic molds, we select molds of standard inner diameter, which is 7.14375~mm, and compare designs of waveguides with cross-section inscribed circle diameter of that length.
As depicted in Fig.~\ref{fig:Efield-distribution-simulation}, a circular area is specified under the waveguide to represent the region of interest, i.e., the area of a well inside the microplate. Fig.~\ref{fig:Efield-distribution-simulation} shows the heat map of the power distribution on the plane of the microplate with different waveguide geometries and without waveguide. We conclude that the power remaining inside the well without waveguide is only 28.6\% of the total power emitted. Comparing different waveguide geometries, a circular cross-section provides a 40.2\% power concentration performance, representing an increase of 11.6\% compared to the no waveguide case.

\begin{figure}
    \centering
    \subfigure[Waveguide length]{\includegraphics[width=0.45\linewidth]{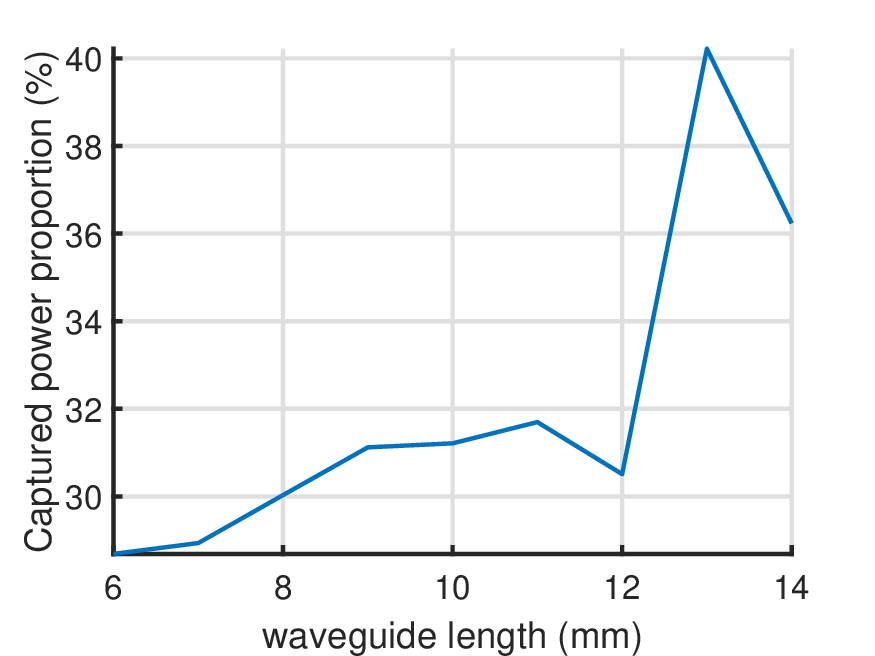}}
    \subfigure[Waveguide shape]{\includegraphics[width=0.45\linewidth]{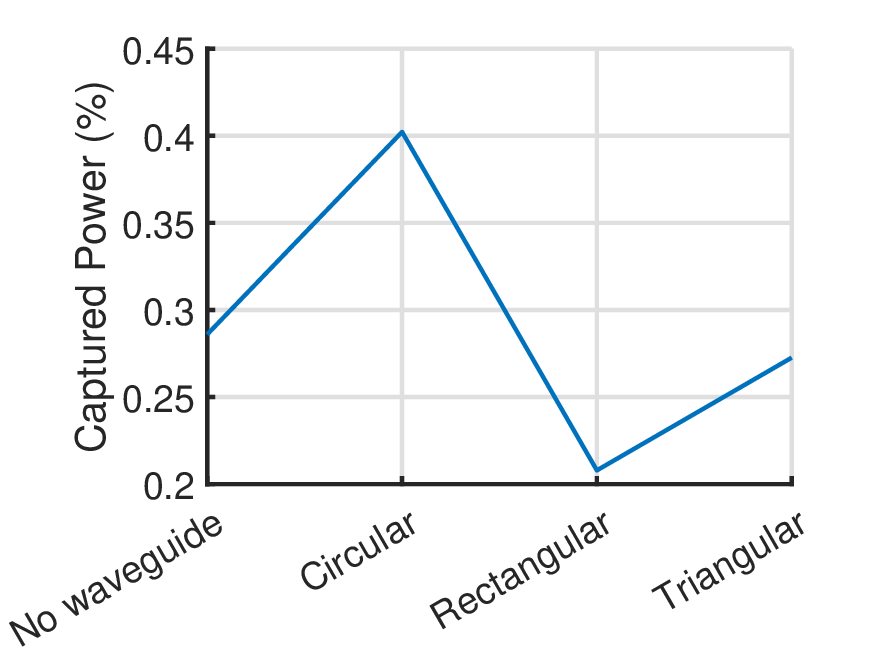}}
    \vspace*{-0.1in}
    \caption{Power of different waveguide configurations}
     \vspace*{-0.2in}
    \label{fig:waveguide-configuration-simulation}
\end{figure}

The length of the waveguide affects its beamforming performance. Fig.~\ref{fig:waveguide-configuration-simulation}(a) shows the captured power percentage in the region of interest. Our results show that with a 11~mm waveguide, the average electric field strength is 1.0552~V/m when the transmitted field strength is 1~dBm, and the percentage reaches 40.2\% when the length is 11~mm. We can further use stretch to control the received electric field strength at the regions of interest. Fig.~\ref{fig:waveguide-configuration-simulation}(b) shows that circular waveguide's power-concentration outperforms the rectangular and triangular cross-section by 19.41\% (Given 20.79\%) and 12.94\% (Given 27.26\%) respectively.

The flexible waveguide \name\ adapts can be stretched and compressed, and thus we select a waveguide length is a good trades-off between concentration and power delivery efficiency. We adapt a circular waveguide with a length of 11~mm. With stretching and compression, the length varies by -40\% to 50\%, i.e. between 6.6~mm to 16.5~mm.

\subsection{Multi-branch waveguide}\label{sec:multibranch}

\begin{figure}
    \centering
    \includegraphics[width=0.7\linewidth]{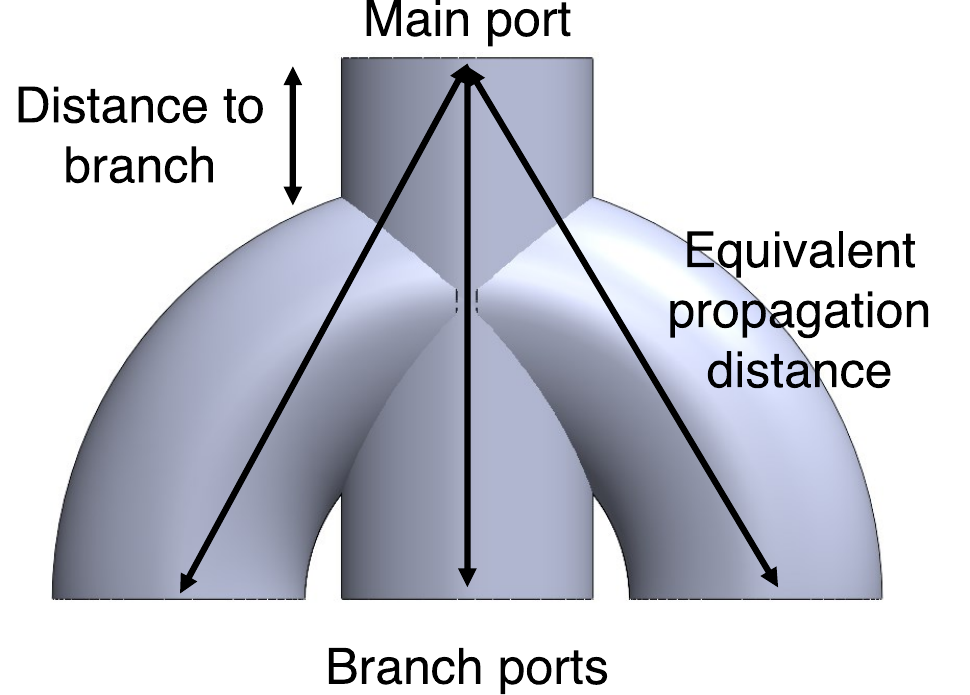}
        \vspace*{-0.1in}

    \caption{Demonstration of the multi-branch waveguide and its design parameters}
    \label{fig:multibranch-waveguide-design}
    \vspace*{-0.2in}
\end{figure}

With single-branch waveguides, \name\ is capable of beamforming power with a higher efficiency towards a desired region. Based on the single-branch waveguide, \name\ further introduces a multi-branch waveguide that provides more freedom in control and more diverse electric field distribution through the plane, as depicted in Figure~\ref{fig:multibranch-waveguide-design}. The multi-branch waveguide operates in two modes. The first mode is a splitting mode, where the transmitter antenna is placed at the main port, and the power from it is splitter equally into three branch ports. The second mode is a concentration mode, where several transmitter antennas are placed at the branch ports and their power is concentrated to the main port.

The key challenge in designing the multi-branch waveguide is that by adding multiple branches to direct the power, the equivalent propagation distance from one input port to the output port increases, and thus decreases the power transfer efficiency as power loss occurs during the propagation. Moreover, the distance from the main port to the branch should be long enough for the waveguide to fully resonate with the transmitter, so that an equivalent electric field is delivered to the branch ports.

We adopt an empirical approach in designing the multi-branch waveguide. To ensure that the power delivered to the branch port is maximized and equivalent, we first fabricate a multi-branch waveguide with a long main port that results in a received signal strength reaching the noise floor at the branch ports. We then gradually cut the length of the main port, and measure the power levels at the branch ports. Through this iterative method, we could find a sweet spot where the output electric field is maximized while preserving the difference of electric field intensity at three output ports to be less than 20\%. In this way, the distance from the main port to the branch is determined to be 5~mm, while the equivalent propagation length is 15~mm. 

\subsection{Nulling}\label{sec:nulling}

In some scenarios, we would like to null the energy to the maximum extent at some locations, say to minimize energy leakage to embryos where TTField therapy is undesired. Although not within the scope of this work, nulling also has potential applications in improving the safety of current TTField systems applied to human tissue by avoiding EM fields on unintended parts of the body.


To null the power, we need multiple time-synchronized transmitters, rather than one single signal source. Since the phase shift caused by wave propagation is negligible, we can simply shift the initial phase by incurring a small time delay at the transmitter to create coherent elimination across the whole plane. We note a downside of nulling is that the power level across the whole area illuminated by RF is decreased, which harms system-wide power efficiency. 

\subsection{Power Control}\label{sec:power-control}

We now devise a system to control the power distribution across the entire microplate on different wells using three methods: (1) selecting the positions of the signal source; (2) tuning the shape of the flexible waveguides; (3) using multi-branch waveguides to concatenate or split the power. 

\noindent\textbf{Designing the Optimization Problem: } First, we note that power emitted by neighboring antennas can add up at the well. Therefore, to take full advantage of the energy emitted by each antenna, we perform an optimization to best fit the desired power levels that will be delivered to the full microplate. Suppose the desired power distribution on the microplate is described by a matrix $\mathbf{P}$, where each element $\mathbf{P}_{ij}$ denotes the desired power level at row $i$ and column $j$. With antennas and configurations of the waveguides and their corresponding radiation pattern on the microplate, we would like to find the optimal placement and configurations to best fit the desired distribution $\mathbf{P}$. Mathematically, let antenna $k$ transmit power $E_k$ with its waveguide configured the power distribution to be $f_k(x,y)$, then the overall power $\mathbf{P}'_{ij}$ of the whole microplate would be 
\begin{equation}
    \mathbf{P}'_{ij}=\sum_{k}E_kf_k(i,j)
\end{equation}

And we would like to minimize the difference between $\mathbf{P}$ and $\mathbf{P}'$. In our context, we minimize the cumulative deviation from the desired radiation value and the measured value, and therefore, the optimization objective is:
\begin{equation}
    \min_{E_k, f_k(x,y)}\quad\sum_{i,j}\lvert\mathbf{P}_{i,j}-\mathbf{P}'_{ij}\rvert
\end{equation}

To solve the optimization problem, we adopt an iterative configuration approach, which needs a one-time configuration for each desired power distribution. \name's configuration requires each antenna and waveguide to be configured exactly once and only needs one step motor (or manual by-hand configuration) during the entire process. 

\noindent\textbf{Configuration Approach: } We start from the well with the highest power in the microplate. To simplify the calculation, we consider the neighboring wells with a maximum distance of 2, since from simulation and evaluation it can be seen that wells far away only experience negligible power leakage. We calculate the $E_k$ and $f_k(x,y)$ within the area. The idea is to adjust $E_k$ and $f_k(x, y)$ to minimize the error within a distance-2 area. However, if the provided power is lower than the required power at the well, it is possible to use an additional transmitter deployed at another location to compensate for the difference. In contrast, if the provided power is higher, it is more difficult to lower it through an additional transmitter. Therefore, in the objective, we add a punishment coefficient to restrain over-powering. We denote the coefficient as $\alpha, \alpha\geq 1$, and we have the objective for each antenna $k$ configuration $E_k, f_k$ as:
\begin{equation}\label{eq:single-antenna-configuration}
    \min_{E_k, f_k}\quad\sum_{\lvert i-i_k\rvert+\lvert j-j_k\rvert\leq 2}\left(\mathbf{P}_{i,j}-\mathbf{P}'_{i,j}\right)\cdot \mathbb{I}\left[\mathbf{P}_{i,j}-\mathbf{P}'_{i,j}\right]
\end{equation}

where the indicator function $\mathbb{I}(\cdot)$ is defined as:
\begin{equation}
    \mathbb{I}\left[x\right]=\begin{cases}
        1 & x\geq 0,\\
        -\alpha & x < 0.
    \end{cases}
\end{equation}

We  fix the configuration of this antenna and waveguide and update the power distribution map. The process is repeated $K$ times across antennas and their waveguides. Our approach is described in Algorithm~\ref{alg:configuration}. We discuss our empirically chosen value of $\alpha$ in Sec.~\ref{sec:results}.

{
\begin{algorithm}
\caption{Process to configure antennas and waveguides}
\label{alg:configuration}
\begin{algorithmic}[1]
\For{$k=1, k\leq K, k\gets k+1$}
    \State Find the well $i_k,j_k$ with maximum power $(i_k,j_k)\gets\argmax_{i,j}\mathbf{P}_{i,j}$.
    \State Fix the antenna and waveguide center at $i_k,j_k$.
    \State Configure antenna and waveguide through Eq.~\eqref{eq:single-antenna-configuration}.
    \State Update the power map: $\mathbf{P}\gets\mathbf{P}-\mathbf{P}'$.
\EndFor
\end{algorithmic}
\end{algorithm}
}

\begin{figure*}[!]
    \centering
    \includegraphics[width=0.9\linewidth]{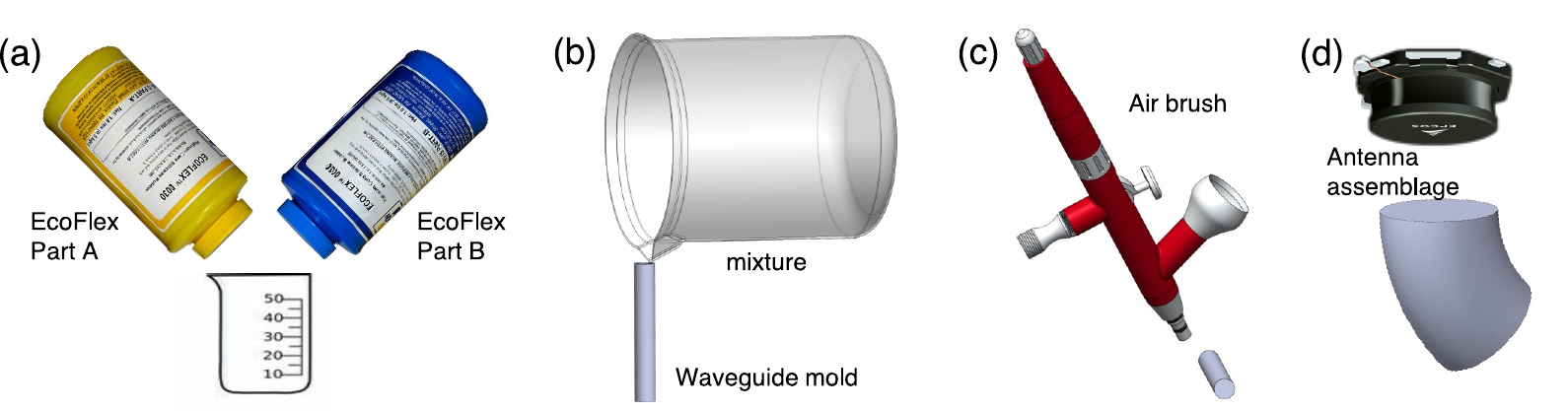}
    \vspace*{-0.15in}
    \caption{Fabrication of the waveguide system: (a) EcoFlex-0030 silicone rubber part A and B are mixed together and degased; (b) The mixture is poured into a mold, degased, and cured under 60 degrees Celsius; (c) The waveguide core is air-brushed with liquid metal; (d) the antenna is assembled onto the waveguide.}
    \vspace*{-0.15in}   
    \label{fig:fabrication}
\end{figure*}

\section{Implementation}\label{sec:implementation}

\subsection{Waveguide Fabrication}

A sketch of the fabrication process is described in Fig.~\ref{fig:fabrication}.

\noindent\textbf{Core:} The silicone core of the waveguide is fabricated through a molding process. 10 grams of Smooth-On EcoFlex 0030 Silicone rubber parts A and B are mixed together, and stirred thoroughly. The mixture is then degassed at below 500~mmHg at room temperature for 2 minutes. Then it is poured into 40~mm long and 7.14375~mm diameter aluminum tubes. The tubes are then degassed for another 2 minutes. After degassing, the height of the Ecoflex fluid mixture varies between 30~mm to 35~mm. The tubes are then baked at 1~atm and 65~degrees Celsius for 2 hours to ensure that the silicone rubber is completely cured. After curing the silicone rubber is peeled out from the aluminum tube using an aluminum s  tick. It is then washed using isopropyl alcohol (IPA) thoroughly to ensure there is no uncured residue on the surface of the silicone rubber core. To fabricate multi-branch waveguides, we use a grafting technique on multiple cores. The cross-section of the connected parts is cut into corresponding shapes. A thin layer of EcoFlex A-B mixture liquid is applied to the connecting points, and used to connect different branches to the main branch. The whole waveguide is then cured under 65 degrees Celsius for another hour. 

\noindent\textbf{Cladding:} A liquid metal cladding is applied to our silicone rubber core. The eutectic Gallium-Indium alloy (EGaIn) is air-brushed on the silicone rubber core using an air gun and Argon gas with 20 passes. The waveguide prototypes held with cleanroom wipes are immersed in EGaIn and cleaned to ensure uniform EGaIn brushing on its cylinder surface. 

\noindent\textbf{Antenna Assemblage:} We use a B82451L1005E402 SMT inductor (TDK Electronics) that operates at the 125~kHz band as the transceiver antenna. The antenna is integrated onto the waveguide to provide robust performance. A thin layer of EcoFlex 0030 silicone rubber is applied and cured between the antenna and the waveguide as glue. We also compare with other acrylic mediums and no obvious difference is observed by using different gluing mediums. 


\subsection{System Implementation}

\noindent\textbf{Textbed:} We conduct tests on a $8\times12$-well microplate. The microplate is 81$\times$123~mm, with each well of diameter 7~mm. The spacing between the centers of each well is 8.5~mm. 

\noindent\textbf{Signals:} We use a HP 8648C 100~kHz-30~GHz signal generator as the signal source. The signal source is capable of generating a maximum of 14~dBm power. To amplify the power, we use a TI LM741OP-AMP power amplifier which can double the transmitted voltage until saturation~\cite{ti-741}. To observe the received signal, we use a Teledyne T3DSO1302A Digital Storage Oscilloscope which has two ports to observe the transmitted and received signal at the same time. To accomplish nulling, we use two signal generators and use the oscilloscope to calibrate the signal from the two generators.

\noindent\textbf{Actuation:} The configuration process involves actuation of the waveguide with a PA-12-22038212R step motor controlled by an Arduino UNO board. The step motor provides a 7000-step control of a total 55.88~mm linear actuation length. The Arduino UNO board is controlled by a laptop.

\noindent\textbf{Zebrafish embryo tests:} We use zebrafish embryos that are 1 day after birth to test if they cause additional change to the electric field distribution. 

\noindent\textbf{Data pre-processing: } All electric field intensity measurement point is a repetitive measurement of 5 times, and no outliers are removed.

\noindent\textbf{Data presentation: } The box plot represents the mean (red line), 50\% confidence region (blue box), and 90\% confidence region (black bar). In the bar plot, the blue bar value represents the mean, and the red bar value represent the $\pm$standard deviation.

\noindent\textbf{Software: } The data processing are all done in MATLAB R2023b.
    

\section{Results}\label{sec:results}

\begin{figure*}
    \centering
    \includegraphics[width=0.75\linewidth]{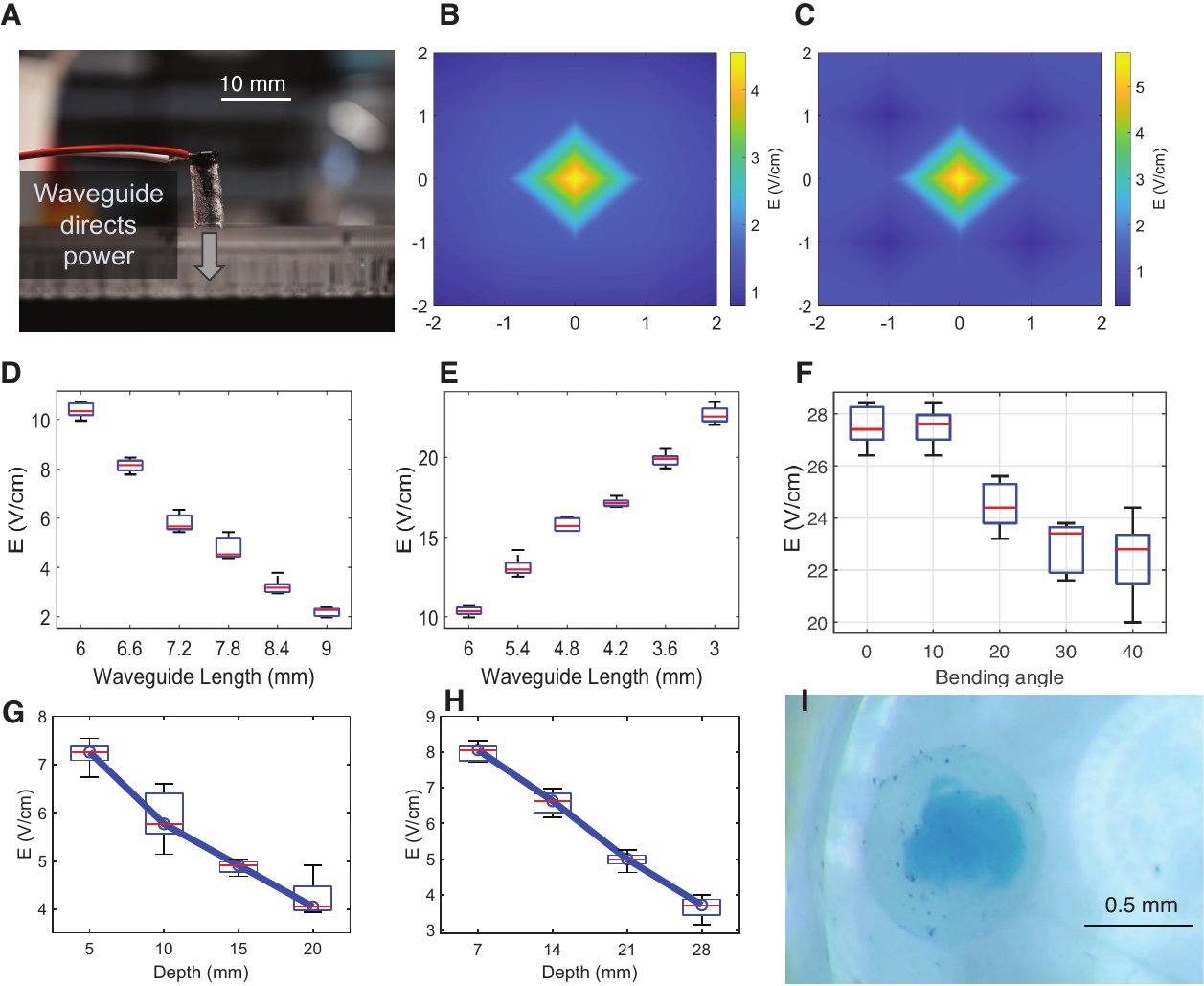}
    \caption{Single branch waveguide. 
    (A) A single branch waveguide that directs power from the generator. 
    (B) Electric field distribution without the waveguide. 
    (C) Electric field distribution with the waveguide shows that the waveguide concentrates more power to the center. 
    (D) With increasing waveguide length, the electric field decreases due to longer transmission line length. 
    (E) With decreasing waveguide length, the electric field increases.  
    (F) When bending the waveguide, the electric field intensity does not change significantly from 0 to 40 degrees bending angle.
    (G) Electric field intensity when transmitting through pork flesh shows a decrease in electric field intensity from 7 V/cm to 4 V/cm for the flesh depth from 5 mm to 20 mm.
    (H) Electric field intensity when transmitting through pork skin shows a decrease in electric field intensity from 8 V/cm to 3 V/cm for skin depths from 7 mm to 28 mm.
    (I) A zebrafish embryo of diameter 0.7 mm to be radiated by the TTField.}
    \label{fig:single-branch}
\end{figure*}

\subsection{Single-branch Waveguide}

We first verify the effectiveness of the single-branch waveguide. We collect and observe the electric field (E-field) distribution and the power distribution across the microplate with one transmitter antenna at $(0, 0)$. A resonating circuit is used to generate a high-power radiance field at 125~kHz. We collect data from grid points $(-2, -2)$ to $(2, 2)$, and the rest of the field in the plot is acquired by linear interpolation. Figure~\ref{fig:single-branch}(B) first shows the E-field intensity distribution when there is no waveguide. The received voltage at the center region of interest reaches 319.8~mV, and it generally decreases to 51.8~mV at the very edge at coordinate $(2, 2)$. The percentage power that is radiated into the region of interest $(0, 0)$ is 39.84\%. 

\noindent\textbf{Beamforming performance:} Next, we perform experiments with a single-branch waveguide. With the same transmission power, the waveguide increases the propagation distance, and thus would decrease the received power values at the region of interest. However, the waveguide effectively increases power concentration capabilities. As shown in Figure~\ref{fig:single-branch}(C), The maximum voltage value, which is observed at the region of interest, is 40.6~mV, and the voltage measured at $(2,2)$ is 7.8~mV. The percentage power that is radiated into the central $(0, 0)$ is 55.0\%, which is 15\% higher than the case when the waveguide is not present. 

\noindent\textbf{Deformation:} Figure~\ref{fig:single-branch}(D-F) shows the output electric field of the flexible waveguide when stretched. We see that stretching the waveguide can decrease the E-field intensity from 27.52~mV to 5.84~mV. Figure~\ref{fig:single-branch}(E) shows that compressing, on the other hand, increases the output electric field from 27.52~mV to 60.08~mV. The change in electric field follows a nearly-linear rule in both stretching and compressing, and thus can be modeled to predict the output electric field intensity for precise control. Finally, Figure~\ref{fig:single-branch}(F) shows that our waveguide is resistant to bending, where the E-field intensity only drops to 22.44~mV with as large as 40 degrees bending. This shows that the flexible waveguide can be easily adapted to mobile environments where waveguide bending occurs.

\noindent\textbf{}

\begin{figure*}[!h]
    \centering
    \includegraphics[width=0.9\linewidth]{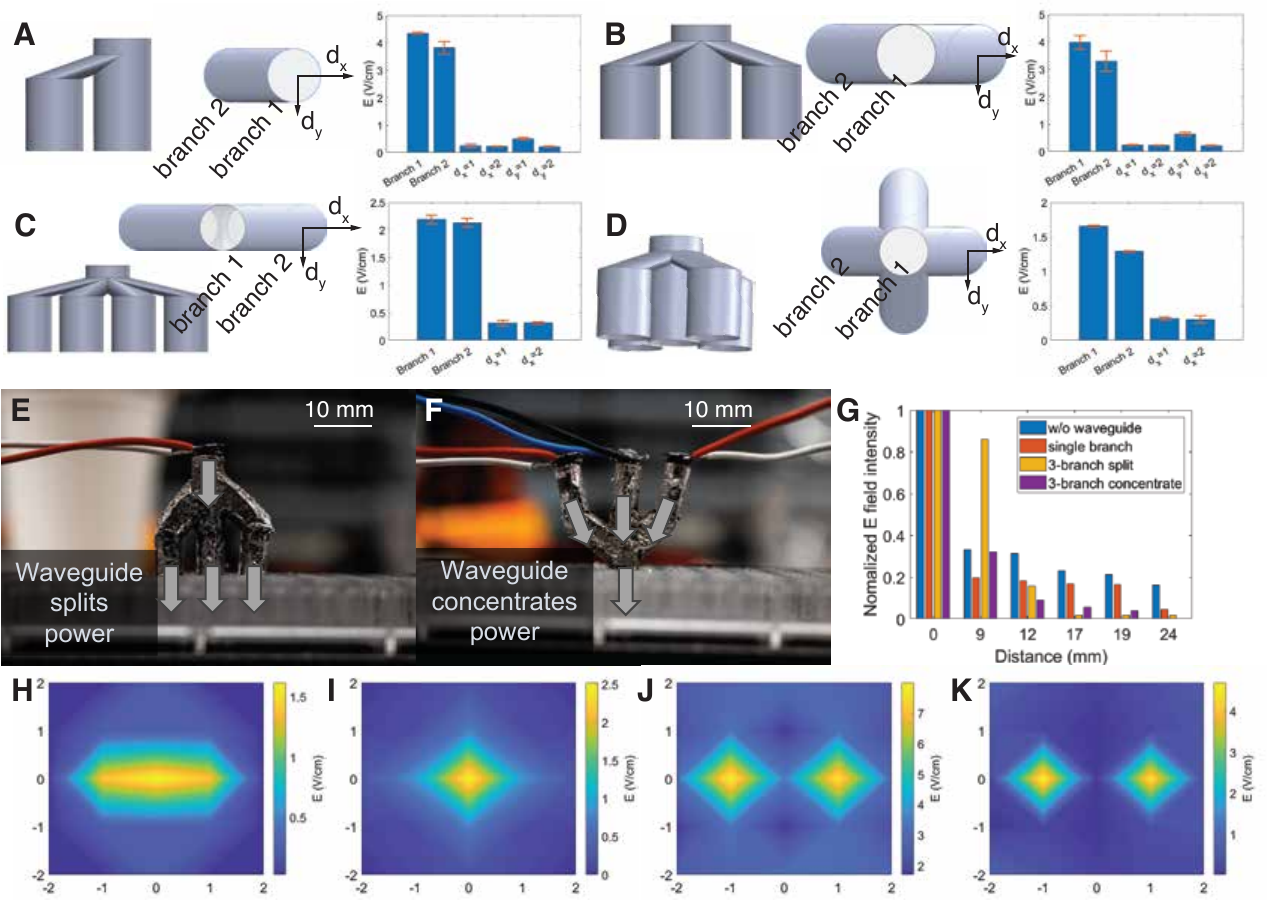}
    \caption{Multi-branch waveguide: 
    (A) 2-branch waveguide and its measured electric field intensity at 143 kHz.
    (B) 3-branch waveguide and its measured electric field intensity at 143 kHz.
    (C) 4-branch waveguide and its measured electric field intensity at 143 kHz.
    (D) 5-branch waveguide and its measured electric field intensity at 143 kHz.
    (E) A three-branch waveguide that splits power into three branches. (F) The three-branch waveguide can also be used to concentrate power from three input ports to one output port. 
    (G) The normalized electric field intensity on the plane with regard to the distance from the central well. 
    (H) Three-branch waveguide split mode delivers E-field in three wells. 
    (I) Three-branch waveguide concentration mode. 
    (J) Two inputs without nulling. 
    (K) Two inputs with nulling remove power in the neighboring areas. }
    \label{fig:multibranch}
\end{figure*}

\begin{figure*}[!h]
    \centering
    \includegraphics[width=0.95\linewidth]{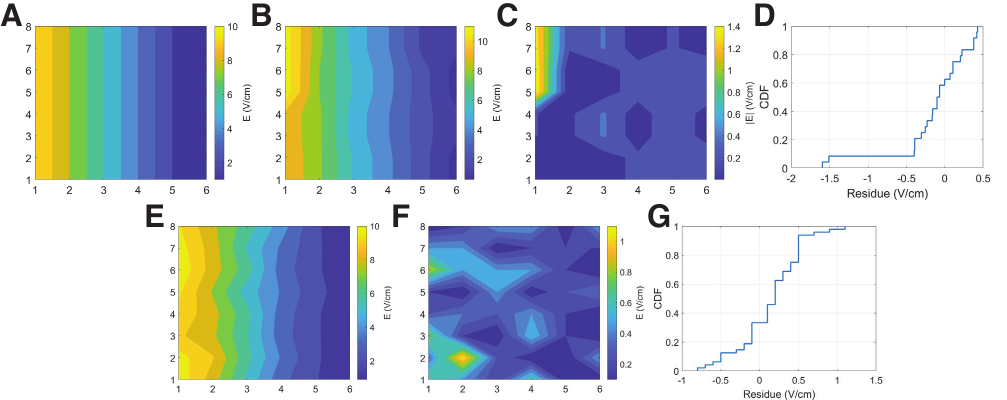}
    \caption{Power Control Algorithm: 
    (A) Desired distribution on the entire plate, with columns 1, 3, ..., 11 as the well with embryos.
    (B) Realized electric field distribution with only single-branch waveguides.
    (C) Difference between the realized and desired distribution with single-branch waveguide.
    (D) Cumulative density function (CDF) of the residue with single-branch waveguide.
    (F) Realized electric field distribution with single and multi-branch waveguides.
    (G) Difference between the realized and desired distribution with multi-branch waveguide.
    (H) CDF of the residue with multi-branch waveguide.}
    \label{fig:algorithm}
\end{figure*}

\subsection{Multi-branch Waveguide}

By expanding the concept of the single-branch waveguide, we can create a multi-branch waveguide where each branch corresponds to a different penetration distance and delivers different E-field intensities.  
The effect of the number of branches on the multi-branch waveguide is evaluated. We propose four designs for the multi-branch waveguide corresponding to 2, 3, 4, and 5 branches. They can deliver different amounts of E-field to the selected region on the microplate. 
Figure~\ref{fig:multibranch}A-D shows the result. With the same top-to-bottom height, the delivered amount of electric field intensity decreases when the number of branches increases, and the electric field intensity can be lower than a long single-branch waveguide, which enables a more compact implementation of a low-intensity electric field for experiments. 
In the figures branch 1 refers to the output branch(es) that is/are closer to the input port, and branch 2 refers to the output branch(es) that is/are farther from the input port. 
$d_x$ and $d_y$ represent the measured point in the well next to the side branch horizontally and vertically, respectively, as depicted in the figure.
For the fixed input power, the 2-branch waveguide provides 4.3 V/cm output E-field intensity on branch 1, and 3.8 V/cm on branch 2. The 3-branch waveguide provides 3.9 V/cm on branch 1 and 3.3 V/cm on branch 2. The 4-branch waveguide provides 2.2 V/cm on branch 1 and 2.1 V/cm on branch 2. The 5-branch waveguide provides 1.6 V/cm on branch 1 and 1.3 V/cm on branch 2. The leak measured at $d_x$ and $d_y$ are all smaller than 0.3 V/cm for all waveguides, and are significantly smaller as compared to the single-branch waveguide. 
The reason why the electric field intensity of side branches is lower than the main branch is that the travel distance of the side branch is longer than the main branch. Moreover, as evaluated in the single-branch waveguide scenario, bending can decrease the electric field intensity. The side branch involves a bend from the main branch towards the side, which also causes a decrease in the side branches.

The multi-branch waveguide can be used to split power from a single transmitter to multiple wells by a dividing mode shown in Figure~\ref{fig:multibranch}E, or to concentrate power from multiple transmitters to a single well, as shown in Figure~\ref{fig:multibranch}F.
We compare the electric field generated by the split mode and concentration mode using the 3-branch waveguide.
For the splitting mode, for the power from one antenna at $(0, 0)$, the three branch ports direct power to $(-1, 0), (0, 0), (1, 0)$, respectively. Fig.~\ref{fig:multibranch}H shows that most electric field intensity is constrained inside the $x=[-1, 1], y=0$ interval. We estimate that the output of the center branch takes around 37\% of the total received power, while the output of the other two branch ports takes around 27.5\%, resulting in a total of 92.4\% of power falling inside the desired wells. The electric field strength and power level decrease compared to the single-branch waveguide, since the overall propagation length almost doubles compared to a single-branch waveguide, and the splitting also distributes the power to a larger area. Fig.~\ref{fig:multibranch}G shows the trend of the E-field distribution, and it can be seen that distance=1 point has higher power due to the splitting mode, and creates 86\% E-field intensity and 74\% power at the branch ports except $(0, 0)$. Moreover, the residual power drops quickly as distance increases.
The electric field strength and power level decrease compared to the single-branch waveguide, since the overall propagation length almost doubles compared to a single-branch waveguide, and the splitting also distributes the power to a larger area. Fig.~\ref{fig:multibranch}H shows the trend of the E-field and power distribution, and it can be seen that distance=1 point has higher power due to the splitting mode, and creates 86\% E-field intensity and 74\% power at the branch ports except $(0, 0)$. Moreover, the residual power drops quickly as distance increases.
For the concentration mode, the power from three antennas is concentrated into one well at $(0, 0)$. Figure~\ref{fig:multibranch}I shows the electric field intensity. 61.1\% power is concentrated at the region of interest, since the waveguide provides a longer propagation length and causes a longer coupling circuit with the antenna. However, the relative power level also decreases compared to a single-branch waveguide due to the longer propagation. The power provided will be almost negligible if only one excitation source is used for such a long waveguide, and therefore the concentration waveguide is capable of providing enhanced beamforming performance in terms of transferred power.

To reduce leakage into other parts, a nulling technique can also be applied, where the initial phase of the input signal in two neighboring output ports can be tuned to differentiate by $\pi$. This results in a signal cancellation in their overlapping region, mainly in the area between the two output ports. 
Fig.~\ref{fig:multibranch}J-K compare the case with and without nulling, with two antennas and waveguides placed at $(-1, 0)$ and $(1, 0)$, respectively. It can be observed that with nulling, the electric field intensity at $(0, 0)$ is almost 0, while without nulling the electric field is non-zero at all places. Also, it is noted that the electric field intensity across the whole plane reduces since two antennas transmitting signals that have opposite phases cancel each other across several locations.

\subsection{Waveguide Array Arrangement}

We evaluate the effect of coefficient $\alpha$ by simulation using the collected E-field output of the waveguide. We choose the best $\alpha$ that produces the optimal result according to the desired distribution to create a waveguide arrangement. 

The effect of the power control algorithm is validated by setting up a desired electric field distribution and using a waveguide to approach the distribution. 
The desired distribution is established by setting each column to the same level of electric field intensity, and thus each row can be combined with a set of chemotherapies.
It can be seen in the evaluation that the first neighboring well carries the most leaked power, while two wells apart are not affected much.
Therefore, the columns of interest are separated by one column each to reduce neighboring leakage. 
There are in total 48 wells of interest, and each column is assigned electric field strengths with 11, 9, 7, 5, 3, 1 V/cm. 
We first use one single-branch waveguide for each well to create the desired distribution. The length of the single-branch waveguide for each well is calculated through the algorithm. We then measure the actual electric field distribution on the plate, shown in Figure~\ref{fig:algorithm}B. The difference between the desired E-field intensity and the measured E-field intensity is shown in Figure~\ref{fig:algorithm}C and the cumulative distribution function (CDF) of the residue is shown in Figure~\ref{fig:algorithm}D. It can be seen that the error spans from -1.5~V/cm to 0.5~V/cm, mainly caused due to the leakages. Therefore, we use the combination of single-branch waveguides with multi-branch waveguides to refine the distribution by leveraging a combination between the single-branch and multi-branch waveguides. Figure~\ref{fig:algorithm}E shows the measured E-field intensity and Figure~\ref{fig:algorithm}F shows the residue, while Figure~\ref{fig:algorithm}G shows the residue CDF. Leveraging the multi-branch waveguide significantly reduces large errors and restrains most errors within the range of -0.5 to 0.5~V/cm.


\section{Conclusion}\label{sec:conclusion}

Currently, TTField evaluation platforms leverage contact electrodes soaked inside culture medium for xenografts. Since the electrodes and the platform is large and bulky, they lack the scalability towards the testing of large-scale combination of TTField with other cancer therapy methods. Note that unlike current electrode-based TTField delivery system, \name\ delivers TTField in circuilar polarization instead of linear polarization. The effect of polarization of TTField over cancer cells remains to be studied.

This paper presents \name, an approach to control RF energy spatially at centimeter-resolution for low-frequency RF (100-500~kHz), where multi-antenna beamforming is infeasible owing to several kilometer-long antenna spacings. \name\ achieves this process through flexible multi-branch waveguides, whose shape can be programmed to control RF energy at fine spatial granularity. We apply \name\ towards applying varied Tumor-Treating Field (TTField) treatment configurations on zebrafish embryos mounted on a microplate that may each potentially contain a single patient's cancer cells through a process called xenografting. We believe \name\ is the initial step towards using xenografting to evaluate and personalize TTField treatments alongside chemotherapies to achieve the best outcomes for the patient. Testing whether \name\ on xenografts accurately models patient outcomes with TTFields requires human trials -- an important area for future work. We also believe future enhancements of \name\ can offer pathways to refine the commercially used TTField treatment platform itself when used on actual patients, say, to avoid unnecessary RF leakage. 

The flexibility of \name\ opens up more opportunities for TTField delivery for in-vitro or in-vivo experiments, since the waveguides are easily attachable. For future researches, the flexibility of the waveguide enables free motion of the subject when the TTField delivery is in effect, and also decreases the chance of irratation and allergy that can be brought by metallic electrodes directly contacting the skin~\cite{wagner2024contact}.

\bibliographystyle{ieeetr}
\bibliography{bibliography}

\end{document}